# N-Polar AlGaN/GaN HBT with High Current Gain ~ 285

Md Saklain Morshed, John Cobbinah, Zane J.-Eddine, Ijaas Mohamed, Jonathan Pratt, Akilesh Srikanth, Chandan Joishi, Siddharth Rajan

**Abstract— III-nitride heterojunction bipolar transistors (HBTs) are promising for high-power and high-frequency applications. Unlike lateral AlGaN/GaN HEMTs, they are less affected by trap-related dispersion and field crowding. However, III-nitride HBTs still exhibit lower performance due to the limitations of p-type GaN. Limitations include inefficient minority-carrier transport and high base resistance. In this work, we demonstrate an N-polar AlGaN/GaN HBT with a compositionally graded base. The graded base introduces distributive negative polarization charge that enhances polarization-induced hole accumulation in the base. Graded base also offers quasi-electric field which assists minority-electron transport through drift, in addition to diffusion. Consequently, the fabricated device achieves a state-of-the-art peak current gain of ~285 and a peak differential current gain of ~380 for N polarity. The HBT also delivers a maximum emitter-area-normalized current density of 20 $kA/cm^2$ for a 10 × 10 $µm^2$ emitter with an open-base and open-emitter breakdown voltages of 57 V and 70 V, respectively, for a 300 nm collector. These results demonstrate the potential of polarization and band engineering to enhance III-nitride HBT performance.**

## I. Introduction

In the last three decades, III-Nitride electronics have been adopted widely in communication, radar, and power applications. GaN-based HEMTs are currently the state-of-art technology for RF and mm-wave power amplifiers [1], [2], [3]. While GaN HEMTs have shown excellent performance and are already inserted in a variety of applications, field management, surface and buffer trap-related dispersion, and self-heating limit their performance[4], [5], [6]. III-nitride heterojunction bipolar transistors (HBTs) are promising candidates for high-power and high-frequency applications[7] because the vertical architecture enables improved thermal and field management, and also eliminates the issues of surface and buffer trap-related dispersion[8]. However, their performance remains constrained by inefficient diffusion limited minority-carrier transport[9] and high acceptor activation energy[10]. In the last few decades, there have been several efforts to demonstration high-performance III-Nitride HBTs, with recent results showing good current gain[11], cutoff frequency ($f_T$) performance (> 20 GHz [12]). However, conventional AlGaN/GaN HBTs typically require relatively thick p-GaN base layers (>70 nm[11], [13], [14], [15], [16], [17], [18]) to maintain moderate Gummel number because of the high Mg acceptor activation energy. Such thick bases increase minority- electron transit distance and recombination, limiting current gain and potential high frequency performance[19].

Polarization and band engineering offer an approach to address these limitations [20]. In N-polar AlGaN/GaN heterostructures, compositional grading can induce a quasi-electric field and distributive negative polarization charge within the base when graded from low composition to high composition AlGaN [21]. The resulting quasi electric field can drift minority-electron toward the collector with a higher velocity along with diffusion[19]. Additionally, distributive negative polarization charge also helps to accumulate additional holes in the base [22], [23]. Combining these effects with a reduced base thickness provides a potential route to improving carrier transport without relying on a conventional thick p-GaN base. Through detailed simulations reported elsewhere, we show that the introduction of graded AlGaN layers in the base can greatly solve the most important challenges associated with III-Nitride HBTs, and enable them to approach state-of-art AlGaN/GaN HEMTs[24].

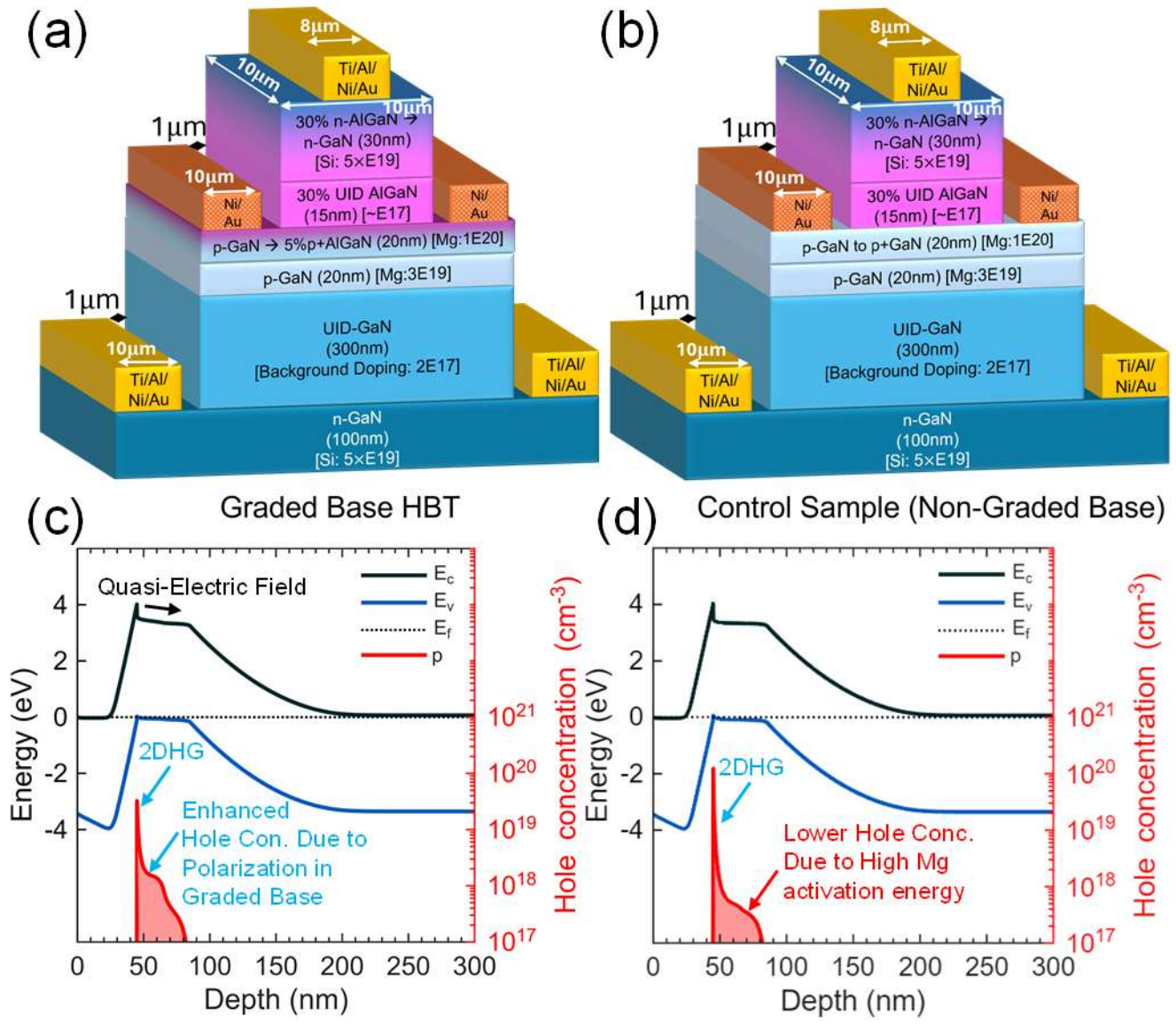

**Fig. 1.** Three-dimensional device schematics of (a) the graded-base HBT and (b) the non-graded-base HBT (control device), with the corresponding simulated energy band diagrams and hole concentration profiles for (c) the graded-base HBT and (d) the non-graded-base HBT, respectively.

In this work, we experimentally demonstrate a regrowth-free N-polar AlGaN/GaN HBT with a base comprising 20-nm p-GaN and 20-nm compositionally graded p-AlGaN (0–5% Al). The device employs a dry-etched base contact with a specific contact resistance of $3.39 × 10^{-3}$ $Ω·cm^2$ and achieves a peak current gain of ~285 and a peak differential current gain of ~380. To the best of our knowledge, this represents the highest reported current gain for an experimental III-nitride HBT in N-

We acknowledge funding from AFOSR FA9550-26-1B165 (Program Manager Dr. Michael Yakes) and ARO DEVCOM W911NF2220163 (Program Manager Dr. Tom Oder).

Md Saklain Morshed, John Cobbinah, Ijaas Mohamed, Jonathan Pratt, Akilesh Srikanth, and Chandan Joishi are with the Department of Electrical and Computer Engineering, The Ohio State University, Columbus, OH 43210 USA (email: morshed.9@osu.edu)

Zane J.-Eddine is with the Institute for Materials and Manufacturing Research (IMR), The Ohio State University, Columbus, OH 43210, USA.

Siddharth Rajan is with the Department of Electrical and Computer Engineering, The Ohio State University, Columbus, OH 43210 USA, also with the Department of Materials Science and Engineering, The Ohio State University, Columbus, OH 43210 USA. (email: rajan.21@osu.edu)

face orientation or MBE growth technique. The device also delivers a maximum emitter-area-normalized current density of 20 kA/cm$^2$ and exhibits open-base and open-emitter breakdown voltages of around 57 and 70 V, respectively, for a 300-nm-thick collector.

## II. DEVICE GROWTH AND FABRICATION DETAILS

Bulk GaN substrates (Mitsubishi Chemical Corporation) with chemically mechanically polished (CMP) epi-ready N-polar surfaces were obtained for this study. The polarity of the substrate surface *prior to growth* was confirmed by observation of 3x3 reflective high energy electron diffraction[25] (RHEED, not shown here) after deposition of atomic Ga, and through roughening of the N-polar surface in hydrochloric acid. The N-polar AlGaN/GaN HBT with graded base was grown on these substrates using a Veeco GEN930 plasma-assisted molecular beam epitaxy (PA-MBE) system using effusion cells for Ga, Al, Si, and Mg, and a Veeco RF plasma source for N. The structure consists of a 100-nm subcollector (Si: $5\times10^{19}$ cm$^{-3}$), a 300-nm collector (UID: $2\times10^{17}$ cm$^{-3}$), a 40-nm base, and a 45-nm emitter. The base consists of 20-nm p-GaN (Mg: $3\times10^{19}$ cm$^{-3}$) and 20-nm p-AlGaN graded from 0 to 5% AlGaN (Mg: $1\times10^{20}$ cm$^{-3}$). The emitter consists of 15-nm UID-$Al_{0.3}Ga_{0.7}N$ and 30-nm n-$Al_{0.3}Ga_{0.7}N$ compositionally graded toward n-GaN (Si: $5\times10^{19}$ cm$^{-3}$). The MBE growth was performed at approximately $10^{-5}$ Torr with an $N_2$ flow rate of 1 sccm and an RF plasma power of 300 W under metal-rich conditions. A control sample with a non-graded 40-nm base (Mg: $3\times10^{19}$ cm$^{-3}$) was also grown using the same growth parameters. In both cases 3 × 3 RHEED reconstructions observed after cool-down of the sample at 230°C as shown in Fig.2(a), consistent with the retention of N polarity in molecular beam epitaxy growth [26].

Post-growth characterization was performed to evaluate the epitaxial structure, strain state, and surface morphology. Fig. 2(b) shows good agreement between the simulated and experimental X-ray diffraction (XRD) ω–2θ scans, confirming the epitaxial layer structure shown in Fig.1(a). Reciprocal space mapping (RSM) further indicates that the epilayers remain fully strained. A 5 × 5 µm$^2$ atomic force microscopy (AFM) scan reveals a surface roughness of 0.7 nm with a clear step-flow growth morphology, consistent with metal-rich MBE growth. Moreover, larger-area AFM scans reveal droplet-related surface craters that also confirm the metal rich growth.

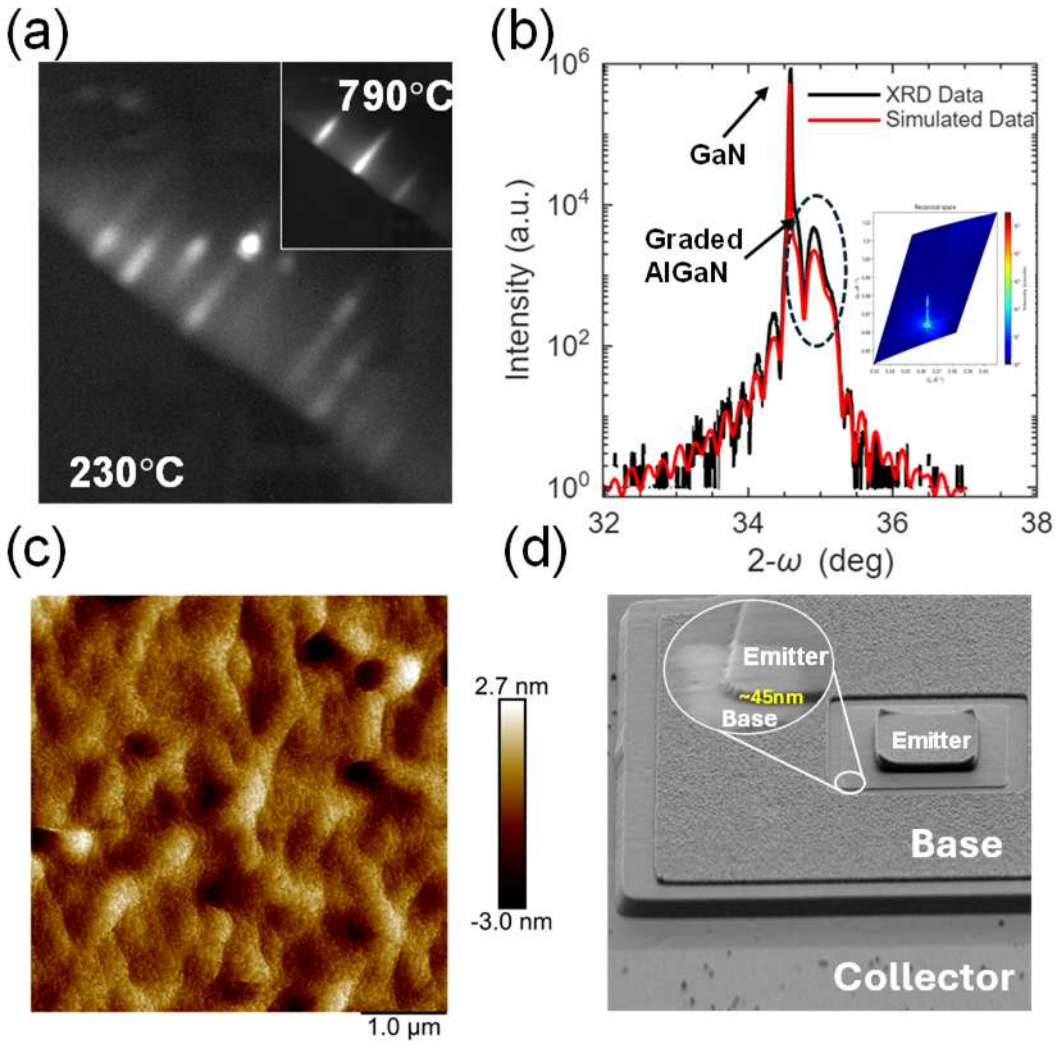

Fig. 2. (a) Post-growth 3 × 3 RHEED reconstruction at 230 °C, confirming the retention of N-polarity. (b) Comparison of simulated and experimental X-ray diffraction (XRD) data for the graded-base HBT. (c) 5 × 5 µm$^2$ AFM image showing an RMS surface roughness of 0.7 nm. (d) SEM image of the graded-base HBT.

Device fabrication began with emitter mesa definition using ICP-RIE with Cl-based plasma, resulting in an etch depth of 45 nm. The base mesa was then defined using the same etching process, with an etch depth of 400 nm. To minimize plasma-induced contact damage, the RF power was reduced from 40 to 8 W toward the end of each etching process. Ni/Au (30/70 nm) metallization was used for the base contacts. The base contacts were sequentially annealed at 400 and 500 °C for 1 min each in an $O_2$ ambient. Before base metal deposition 5 min BOE dip was performed to remove native oxide. Finally, Ti/Al/Ni/Au (30/120/30/100 nm) metallization was used for the emitter and collector contacts. An SEM image of the device is shown in Fig. 2(d).

## III. RESULTS AND DISCUSSIONS

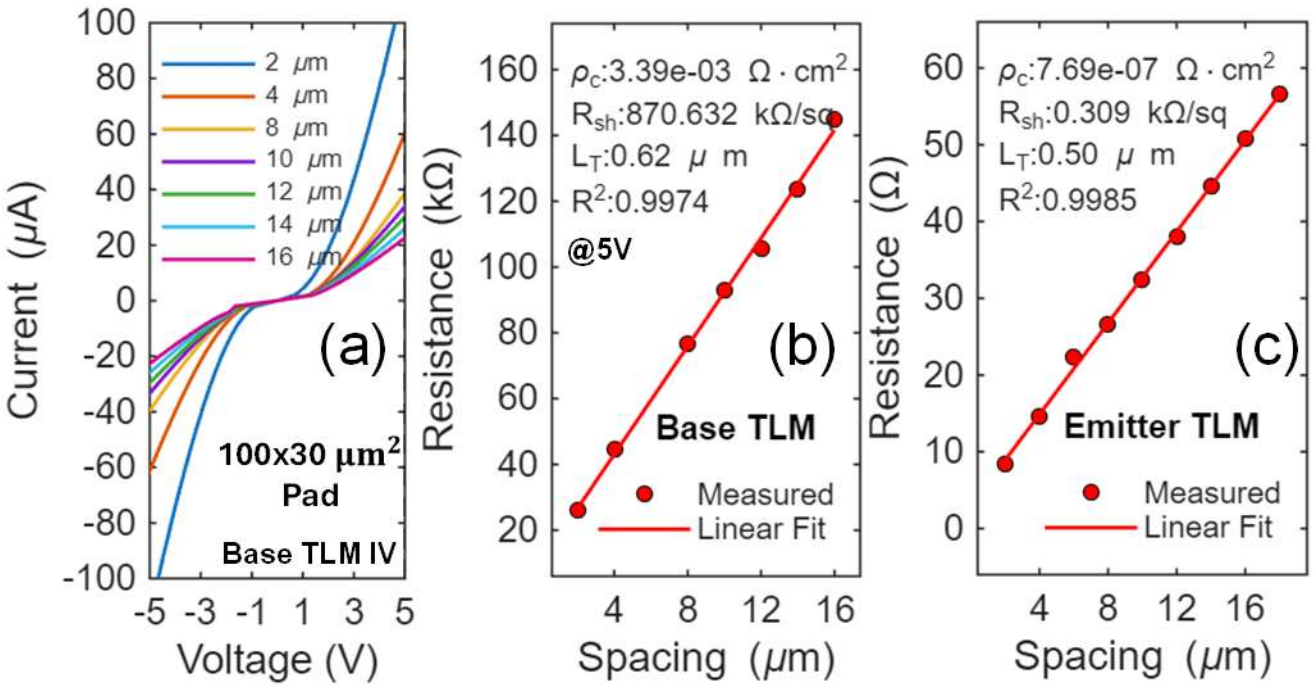

Fig. 3. TLM characteristics: (a) Base IV (b) Base TLM (b) Emitter TLM

The electrical properties were characterized using linear transfer length method (TLM) measurements with 100 × 30 µm$^2$ pads with mesa isolation are presented in Fig. 3. The extracted emitter and base sheet resistances are 309 Ω/sq and 870 kΩ/sq, with corresponding specific contact resistances of $7.69\times10^{-7}$ and $3.39 \times 10^{-3}$ Ω·cm$^2$, respectively. Circular TLM measurements yield a collector sheet resistance of 7.5 Ω/sq (thanks to the bulk N polar n-GaN substrate) and a specific contact resistance of $3.23 \times 10^{-6}$ Ω·cm$^2$. Despite the polarization-induced hole accumulation predicted by simulation (Fig. 1(c)), the measured base sheet resistance remains high. We attribute this high sheet resistance to alloy scattering of p-AlGaN, which can reduce hole mobility. Hall measurements were not performed because of the metal-rich MBE growth conditions that could increase the likelihood of leakage during transport measurement. In addition, the simulated 2DHG shown in Fig. 1(c)-(d) can be depleted under equilibrium due to high oxygen incorporation[27] in the UID-AlGaN film. However, we expect the 2DHG to reappear under forward bias at the base–emitter junction. This carrier accumulation is expected to reduce the base resistance during actual device operation. A CV measurement at base-emitter junction is not reliable due to high lateral spreading resistance to characterize the presence of 2DHG.

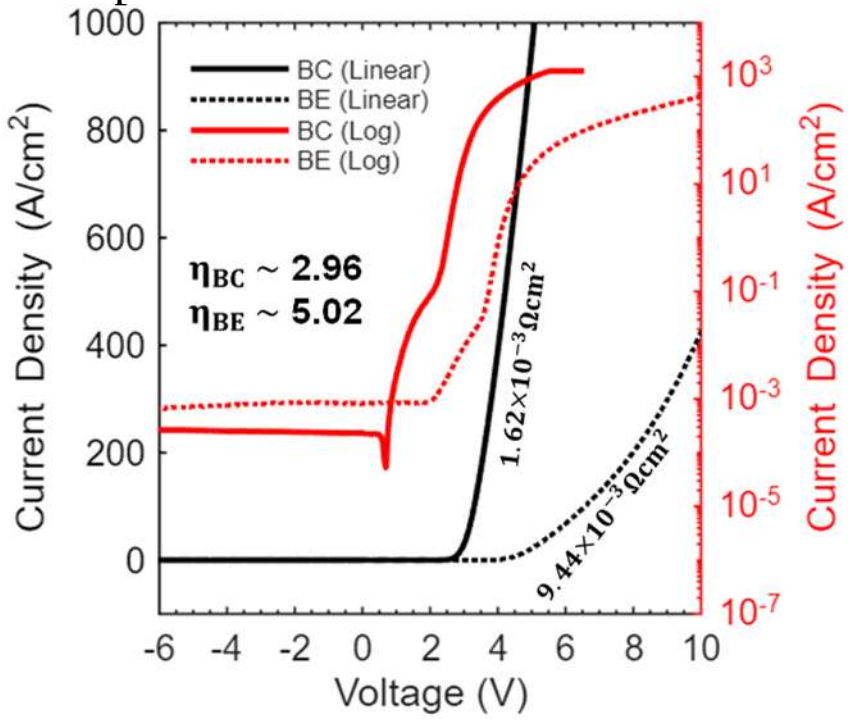

Fig. 4. Measured current–voltage characteristics of the base–emitter and base–collector junction diodes.

The base–collector (BC) and base–emitter (BE) junctions exhibit specific on-resistances of $1.63 \times 10^{-3}$ and $9.44 \times 10^{-3}$ $\Omega \cdot cm^2$, respectively, with corresponding ideality factors of 2.96 and 5.02 [Fig. 4]. The higher BE on resistance is attributed to lateral current spreading through the resistive base.

The common-emitter Gummel characteristics were measured at a fixed $V_{CE}$ of 15 V. The graded-base device exhibits a peak dc current gain of ~285 and a peak differential current gain of ~380 [Fig. 5]. The dc current gain is defined as $\beta = I_C/I_B$, while the differential current gain is defined as $dI_C/dI_B$. In contrast, the control device with a non-graded base exhibits a peak dc current gain of only ~7 and a peak differential gain of ~10. The cross over of base-collector current in graded base HBT happens much earlier at 3.15V compared to control sample at ~8V.

Both devices are expected to have nearly identical emitter injection efficiency because they share the same emitter design. Therefore, the improvement in current gain for graded base HBT is primarily attributed to the enhanced base transport factor. In a conventional non-graded base, minority-carrier transport is dominated by diffusion. However, in the graded base, minority electrons are transported through both diffusion and field-assisted drift. The quasi-electric field (theoretically ~70kV/cm) originates from the conduction-band gradient shown in Fig. 1(c)[19]. This field accelerates minority electrons toward the collector and enhances their transport across the base. Furthermore, the expected induced hole concentration due to distributive negative polarization helps to solve the Webster effect[28]. The graded-base device also exhibits lower charge accumulation in the base than the control device. This reduces minority-carrier recombination and delays the onset of ambipolar transport. The graded device delivers a maximum collector current of approximately 20 mA at $V_{BE} = 10$ V. This corresponds to an emitter-area-normalized current density of 20 $kA/cm^2$ for a $10 \times 10$ $\mu m^2$ emitter.

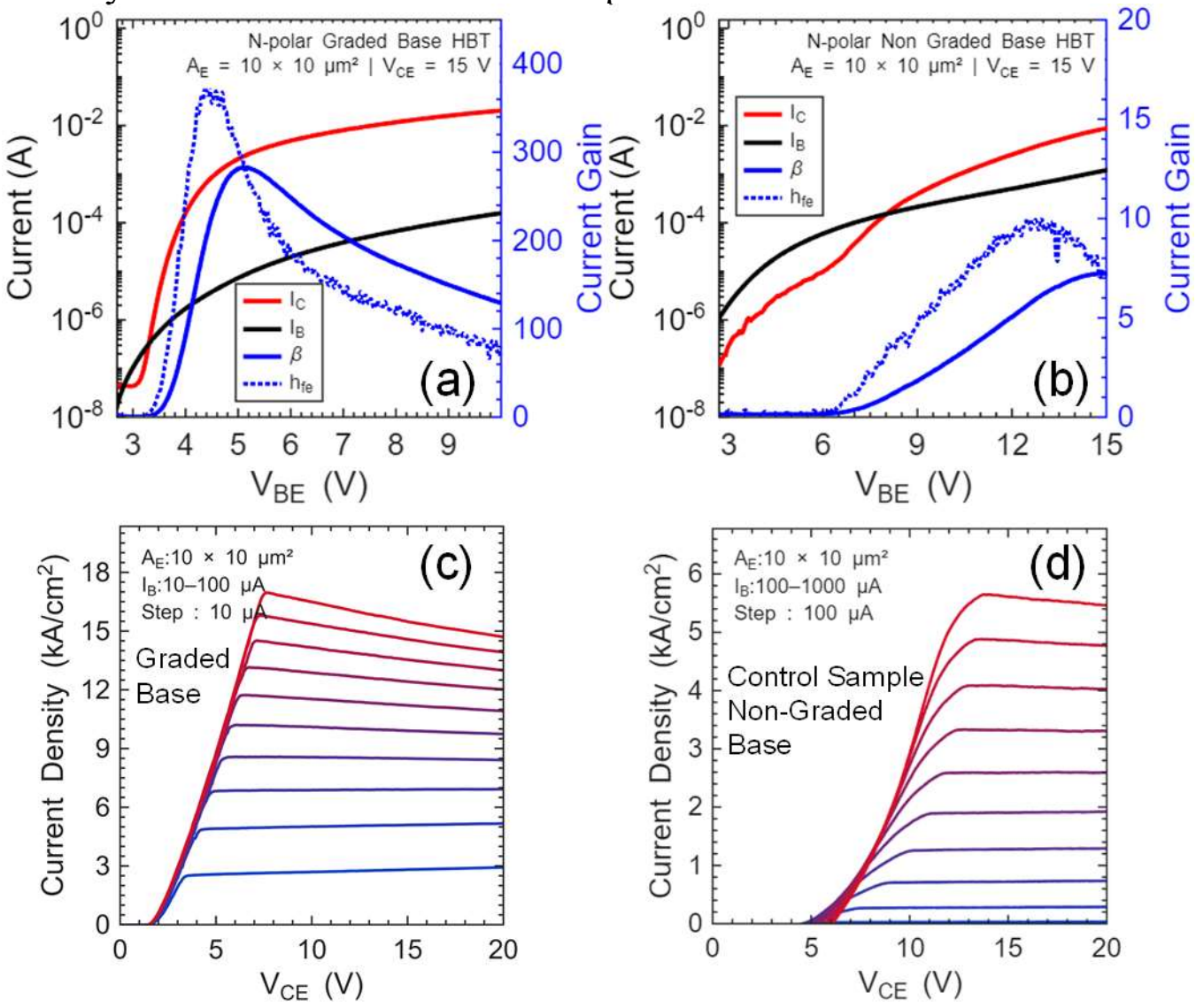

Fig. 5. Common-emitter Gummel characteristics measured at a fixed collector–emitter voltage ($V_{CE}$) of 15 V for an emitter area of $\mathbf{10 \times 10}$ $\mu m^2$ for (a) graded base and (b) non-graded base HBT. Measured common-emitter output characteristics showing collector current ($I_C$) as a function of collector–emitter voltage ($V_{CE}$) at different base currents ($I_B$) for (a) graded base and (b) non-graded base HBT

The common-emitter output characteristics were measured by sweeping $V_{CE}$ from 0 to 20 V in 0.05-V steps. The base current ($I_B$) was varied from 10 to 100 µA in 10-µA increments. The graded-base HBT exhibits an offset voltage of 1.5 V and a knee voltage of approximately 8 V at $I_B$ = 100 µA and $I_C$ = 15 mA. In contrast, the control device exhibits a much larger offset voltage of >5 V, likely due to plasma-induced damage. Self-heating becomes pronounced in the graded-base device at current densities exceeding 15 $kA/cm^2$. However, the non-graded control device exhibits much earlier (5 $kA/cm^2$.) thermal effects.

The effect of the quasi-electric field is further evaluated by calculating the current gain as a function of the grading-induced quasi-electric field for different diffusion coefficients in Fig. 6(a). The non-graded control device exhibits significantly lower current gain due to the absence of a quasi-electric field and its lower diffusion coefficient. In contrast, the graded-base HBT achieves higher current gain owing to the enhanced quasi-electric field (~70 kV/cm) and diffusion coefficient (>5 $cm^2/s$). The latter is attributed to the increased base hole concentration induced by negative polarization charges, as predicted by the band diagram in Fig. 1(c). The higher hole concentration suppresses ambipolar transport, thereby mitigating its impact on the minority-carrier diffusion coefficient.

The device exhibits an open-base breakdown voltage ($V_{CEO}$) of 57 V and an open-emitter breakdown voltage ($V_{CBO}$) of 70 V[Fig. 6 (b)]. Fig.6(c) compares the peak current gain vs peak current density for the demonstrated device and previously reported experimental AlGaN/GaN HBTs. The demonstrated device achieves a record peak current gain of 285, the highest reported for both N-polar and MBE grwth method AlGaN/GaN HBTs to the best of our knowledge. Compared with non-graded N-polar HBT, the substantial improvement in current gain highlights the benefits of compositional grading. These results demonstrate the importance of polarization and band engineering in enhancing minority-carrier transport in N-polar AlGaN/GaN HBTs for ext generation AlGaN/GaN RF HBTs.

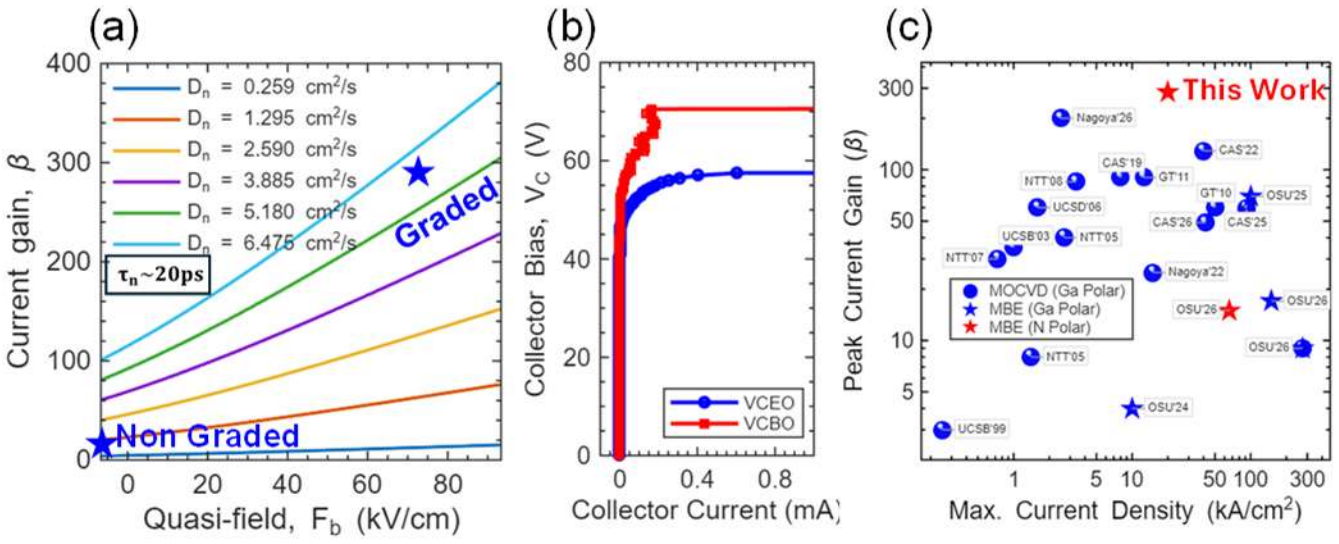

Fig. 6. (a) Numerical estimation of current gain as a function of quasi-electric field for different diffusion coefficients of minority carriers (b) Breakdown characteristics showing the open-base ($V_{CEO}$) and open-emitter ($V_{CBO}$) breakdown voltages of the 300-nm-collector N-polar AlGaN/GaN HBT. (c) Comparison of peak current gain versus peak current density for reported experimental III-nitride HBTs emp loying different growth approaches [7], [11], [13], [13], [13], [14], [15], [16], [17], [18], [29], [30], [31], [32], [33], [34], [35], [36], [37], [38], [39], [40], [41].

## IV. CONCLUSION

We have experimentally demonstrated a regrowth-free N-polar AlGaN/GaN HBT incorporating a compositionally graded base. The device achieves a state-of-art peak current gain of ~285, a peak differential current gain of ~380, and a maximum emitter-area-normalized current density of 20 $kA/cm^2$. The simulated band profile indicates polarization-induced hole accumulation and a grading-induced quasi-electric field that can facilitate minority-electron transport. These results demonstrate the potential of combining polarization and band engineering with base-thickness reduction to improve the current gain performance of N-polar III-nitride HBTs.